\documentclass[journal]{IEEEtran}

\usepackage[utf8]{inputenc}
\usepackage{amsmath,amssymb,amsthm,bm}
\usepackage{cite}
\usepackage{booktabs,array}
\usepackage{graphicx,placeins}
\usepackage{algorithm,algpseudocode}
\usepackage{needspace,etoolbox}
\usepackage{hyperref}
\hypersetup{colorlinks,
    linkcolor=blue,
    anchorcolor=black, urlcolor=blue,
    citecolor=blue}

\floatname{algorithm}{Algorithm}
\algrenewcommand\algorithmicrequire{Input:}
\algrenewcommand\algorithmicensure{Output:}
\newcounter{paperremark}
\newcommand{\paperremark}[1]{\refstepcounter{paperremark}\label{#1}\textit{Remark~\thepaperremark}:}
\newcommand{\panelref}[2]{\hyperref[#1]{\ref*{#1}(#2)}}
\newtheorem{theorem}{Theorem}
\newtheorem{proposition}{Proposition}
\newtheorem{lemma}{Lemma}
\newtheorem{corollary}{Corollary}

\newcommand{\tr}{\operatorname{tr}}

\title{\huge{Near-Oracle CRB Optimization for OFDM-Based Multi-Target Ranging With Limited Prior Information}}
\newcommand{\TangEmail}{\mbox{213242730@seu.edu.cn}}
\newcommand{\LuEmail}{\mbox{213243917@seu.edu.cn}}
\newcommand{\ZengEmail}{\mbox{213242848@seu.edu.cn}}
\newcommand{\ChenEmail}{\mbox{213241495@seu.edu.cn}}

\author{
    Jialan~Tang,
    Fan~Liu,~\IEEEmembership{Senior Member,~IEEE},
    Yuyang~Lu,
    Pinjun~Zeng,\\
    Xiaoyang~Chen,
    Yifeng~Xiong,~\IEEEmembership{Member,~IEEE},
    and Shi~Jin,~\IEEEmembership{Fellow,~IEEE}%
    \thanks{This work was supported in part by the National Science and Technology Major Projects of China under Grant 2025ZD1302000, and in part by the National Natural Science Foundation of China (NSFC) under Grant 62522107. (\textit{Corresponding authors: Fan Liu; Shi Jin.})}%
    \thanks{J. Tang and Y. Lu are with the School of Information
Science and Engineering, Southeast University,
Nanjing 210096, China
(\mbox{e-mail:} \TangEmail, \LuEmail).}%
\thanks{P. Zeng and X. Chen are with the Chien-Shiung Wu College,
Southeast University, Nanjing 211102, China
(\mbox{e-mail:} \mbox{\ZengEmail, \ChenEmail}).}%
    \thanks{F. Liu and S. Jin are with the National Mobile
    Communications Research Laboratory, Southeast University,
    Nanjing 210096, China
    (e-mail: fan.liu@seu.edu.cn, jinshi@seu.edu.cn).}%
    \thanks{Y. Xiong is with the Department of Communication
    Engineering, Beijing University of Posts and Telecommunications,
    Beijing 100876, China
    (e-mail: yifengxiong@bupt.edu.cn).}
}
\hypersetup{pdftitle={Near-Oracle CRB Optimization for OFDM-Based Multi-Target Ranging With Limited Prior Information},pdfauthor={Jialan Tang, Fan Liu, Yuyang Lu, Pinjun Zeng, Xiaoyang Chen, Yifeng Xiong, Shi Jin},pdfsubject={Effective delay information with unknown complex amplitudes and robust design over a geometry region}}
\begin{document}
\maketitle
\begin{abstract}
Cramér–Rao bound (CRB) optimization for sensing generally requires knowledge of the ground truth of the parameters to be estimated. Bayesian Cramér–Rao bound (BCRB) optimization, on the other hand, requires prior distributions that are often unavailable in practice. Motivated by these limitations, we investigate multi-target ranging CRB optimization with limited prior information in orthogonal frequency-division multiplexing (OFDM) systems. By exploiting the structure of the equivalent Fisher information matrix (EFIM), we derive an upper bound on the ranging CRB whose minimization is independent of the unknown complex scattering coefficients. We further establish the optimality of symmetric power allocation for minimizing this bound. This leads to a convex robust power allocation framework that requires only the number of targets and coarse knowledge of their relative geometry, without assuming any prior distributions. Our analysis reveals that maximizing the effective bandwidth, although optimal for single-target ranging, may severely compromise multi-target ranging accuracy due to inter-target information coupling. Numerical results show that the proposed design incurs less than a 3\% increase in the average ranging CRB compared to an oracle with perfect knowledge of all target parameters.
\end{abstract}

\section{Introduction}\label{sec:intro}


\IEEEPARstart{I}{ntegrated} sensing and communication (ISAC) has been recognized as a key usage scenario for sixth-generation (6G) wireless networks~\cite{survey,itu2160}. Reusing communication signals and infrastructure allows the same transmission to carry data and probe the physical environment~\cite{sturm}. As a fundamental sensing task, ranging plays a central role in various ISAC applications, including environmental monitoring, autonomous driving, and unmanned aerial vehicle detection. 

OFDM, the dominant waveform in modern wireless communication systems, has recently been shown to achieve the lowest average ranging sidelobes among orthogonal modulation schemes under quadrature amplitude modulation (QAM) or phase-shift keying (PSK) signaling~\cite{sidelobe}, making it particularly attractive for ISAC. In addition to its inherent ranging advantages, OFDM allows flexible power allocation across subcarriers, providing an effective means of shaping the sensing properties of the waveform~\cite{graff}. Existing studies on OFDM power allocation for sensing have primarily focused on optimizing the autocorrelation function (ACF). For random OFDM signals, the authors of~\cite{pa} established the optimality of uniform power allocation in minimizing the expected integrated sidelobe level and further revealed a tradeoff between mainlobe width and sidelobe level in the presence of frequency-domain zero padding. Beyond power allocation, symbol-level precoding was employed in~\cite{rd} to suppress sidelobes induced by random data modulation in the delay--Doppler domain of multi-input multi-output (MIMO)-OFDM systems, while interpolation techniques were proposed in~\cite{mura} to mitigate sidelobes arising from partial time--frequency resource occupancy. While these studies aim to improve the resolution and ambiguity properties of OFDM waveforms, neither the ACF nor the ambiguity function (AF) directly quantifies the accuracy of joint parameter estimation in multi-target scenarios. To this end, the CRB provides a more direct design criterion by characterizing the fundamental limits of local parameter estimation accuracy~\cite{driusso}.

CRB-based waveform design has been extensively studied in radar sensing and ISAC~\cite{li2008,bica}. In~\cite{beam}, optimal ISAC beamforming strategies were developed by minimizing the CRB for target parameter estimation subject to communication quality-of-service constraints. For nonlinear estimation problems such as angle and delay estimation, however, the CRB generally depends on the ground truth of the parameters to be estimated, which is often unavailable at the waveform design stage. The BCRB offers an alternative design criterion by incorporating the prior distributions of unknown parameters~\cite{renaux}. In~\cite{xiongtrade}, the fundamental tradeoff between the BCRB and communication rate was characterized, revealing the deterministic-random tradeoff inherent in ISAC signaling. Subsequent studies have developed BCRB-based transmit optimization methods, including transmit covariance optimization exploiting prior target location distributions~\cite{xuprior,houprior} and beamforming optimization based on uplink-downlink duality~\cite{duality}. Nevertheless, accurate prior distributions may be as difficult to acquire as the ground truth itself. Moreover, unlike the classical CRB, the BCRB is not generally tight even in the asymptotic regime~\cite{matchedbayes,aharon}, limiting its effectiveness as a waveform design criterion.

The dependence on accurate parameter knowledge has also motivated the development of robust CRB optimization methods~\cite{zhangrobust2026}. In~\cite{shahmansoori}, robust subcarrier power allocation was investigated for OFDM-based wireless localization under uncertainties in both channel coefficients and user positions. Sensor placement was optimized in~\cite{aubry} by minimizing the average or worst-case CRB over a prescribed region of possible source locations. More recently, robust ISAC beamforming strategies were developed in~\cite{xing} under deterministic and statistical models of target angle estimation errors. For single-target sensing, the unknown scattering coefficient can often be excluded from CRB optimization, since the CRB is inversely proportional to its squared magnitude~\cite{dogrange}. This property, however, does not generally hold in multi-target scenarios, where the scattering coefficients, target geometry, and waveform parameters are coupled in the Fisher information matrix (FIM)~\cite{teacher}. Exploiting the structure of the multi-target CRB to resolve such coupling is therefore of particular importance in reducing the prior information required for waveform optimization.

Motivated by the above observations, in this paper, we investigate CRB-oriented power allocation design for OFDM-based multi-target ranging with limited prior information. Our key idea is to exploit the structure of the FIM to reduce the dependence of CRB optimization on unknown target parameters. In particular, we show that power allocation can be optimized without any knowledge of the complex scattering coefficients, while only coarse information about the relative target geometry is required. Despite such limited prior information, numerical results demonstrate that the proposed design achieves nearly the same ranging CRB as an oracle with perfect knowledge of all target parameters. The main contributions of this paper are summarized as follows.

\begin{itemize}

\item We derive an upper bound on the multi-target ranging CRB that separates the unknown complex scattering coefficients from the power allocation. This allows us to minimize the bound without any knowledge of the scattering magnitudes or phases. We further show that, under symmetric power allocation, the proposed optimization criterion is exactly equivalent to the worst-case normalized CRB over all possible complex scattering coefficients.

\item We establish explicit relationships between the multi-target CRB, the root-mean-square (RMS) bandwidth, and the ACF of OFDM waveforms. Through a closed-form CRB analysis for the two-target case, we reveal the distinct roles of the ACF mainlobe curvature, sidelobe levels, and their derivatives in determining ranging accuracy. We further quantify the gap between the ranging CRB and its worst-case value over all scattering phases in terms of inter-target information coupling, and explain why maximizing the RMS bandwidth, although optimal for single-target ranging, may severely compromise multi-target ranging accuracy.

\item We develop a robust power allocation framework that requires only the number of targets and bounds on their adjacent delay spacings and total delay span, without assuming any prior probability distributions. We show that symmetric power allocation can be imposed without loss of optimality in the proposed robust design, and reformulate the problem over a finite set of candidate geometries as an equivalent semidefinite program (SDP), which is solved via constraint generation. Numerical results demonstrate that the proposed design incurs less than a 3\% increase in the average ranging CRB over the oracle benchmark in the considered sparse and dense target scenarios.

\end{itemize}

The remainder of this paper is summarized as follows. Section~\ref{sec:system} introduces the signal model. Sections~\ref{sec:analysis} and~\ref{sec:robust} present the information analysis and robust optimization, respectively. Section~\ref{sec:results} reports numerical results, and Section~\ref{sec:conclusion} concludes the paper.

\textit{Notation:} Bold lowercase letters denote vectors and bold uppercase letters denote matrices. The superscripts $(\cdot)^T$, $(\cdot)^H$, and $(\cdot)^*$ denote transpose, Hermitian transpose, and complex conjugation, respectively. For a complex number $z$, $\Re\{z\}$ and $\Im\{z\}$ are its real and imaginary parts, while $|z|$ and $\arg(z)$ are its magnitude and phase. We use $\tr(\mathbf{A})$ for the trace of $\mathbf{A}$ and $\operatorname{diag}(\mathbf{x})$ for the diagonal matrix with $\mathbf{x}$ on its main diagonal. The sets of real and complex numbers are denoted by $\mathbb{R}$ and $\mathbb{C}$, with $j=\sqrt{-1}$. We denote by $\mathbf{I}_N$ the $N\times N$ identity matrix and by $\mathbf{0}$ and $\mathbf{1}$ the all-zero and all-one vectors or matrices of appropriate dimensions. For a Hermitian matrix $\mathbf{A}$, $\mathbf{A}\succeq\mathbf{0}$ ($\mathbf{A}\succ\mathbf{0}$) indicates that $\mathbf{A}$ is positive semidefinite (positive definite). The Euclidean norm is denoted by $\|\cdot\|_2$ and expectation by $\mathbb{E}[\cdot]$. Finally, $\mathcal{CN}(\mathbf{0},\mathbf{R})$ denotes a circularly symmetric complex Gaussian distribution with zero mean and covariance matrix $\mathbf{R}$.
\addtolength{\abovedisplayskip}{-1pt}
\addtolength{\belowdisplayskip}{-1pt}
\addtolength{\belowdisplayshortskip}{-1pt}
\section{Signal Model and Problem Formulation}\label{sec:system}

\subsection{Multi-Target OFDM Signal Model}\label{sec:signal}

Consider a monostatic OFDM sensing system with $N$ equally spaced subcarriers and subcarrier spacing $\Delta f$, where $N$ is assumed to be even. Taking the center of the occupied frequency band as the reference, we define the angular frequency of the $n$-th subcarrier as
\begin{equation}
    \omega_n = 2\pi \Delta f \left(n-\frac{N+1}{2}\right), \quad n=1,\ldots,N.
\end{equation}
The corresponding delay resolution is $T_s=1/(N\Delta f)$.

Assume that there are $L$ point targets in the sensing scene, with round-trip propagation delays and complex scattering coefficients collected in
\begin{equation}
    \boldsymbol{\tau}=[\tau_1,\ldots,\tau_L]^{T}, \quad \boldsymbol{\beta}=[\beta_1,\ldots,\beta_L]^{T},
\end{equation}
respectively, where $\beta_\ell\neq 0$ for all $\ell$. The corresponding target ranges are given by $r_\ell=c\tau_\ell/2$, where $c$ denotes the speed of light. Without loss of generality, the targets are indexed in ascending order of their delays, i.e., $\tau_1<\tau_2<\cdots<\tau_L$, within an unambiguous delay interval of length $1/\Delta f$.

Let $p_n$ denote the transmit power allocated to the $n$-th subcarrier, and define the power allocation vector as $\mathbf{p}=[p_1,p_2,\ldots,p_N]^T$. We assume that the target parameters remain constant over the observation interval, with negligible or compensated Doppler shifts and a sufficiently long cyclic prefix (CP) to avoid inter-symbol interference. Upon removing the phases of the known transmit symbols, the received signal at the $n$-th subcarrier can be expressed as
\begin{equation}
    y_n=\sqrt{p_n}\sum_{\ell=1}^{L}\beta_\ell e^{-j\omega_n\tau_\ell}+z_n,
    \label{eq:received_signal}
\end{equation}
where $z_n$ denotes additive white Gaussian noise with zero mean and variance $\sigma^2$. The complex scattering coefficients are assumed to be frequency-independent over the occupied bandwidth.

By collecting the received signals across all subcarriers into $\mathbf{y}=[y_1,y_2,\ldots,y_N]^{T}$, we rewrite \eqref{eq:received_signal} in matrix form as
\begin{equation}
    \mathbf{y}=\mathbf{A}(\mathbf{p},\boldsymbol{\tau})\boldsymbol{\beta}+\mathbf{z},
    \label{eq:signal_model}
\end{equation}
where $\mathbf{z}\sim\mathcal{CN}(\mathbf{0},\sigma^2\mathbf{I}_N)$, and $\mathbf{A}(\mathbf{p},\boldsymbol{\tau})\in\mathbb{C}^{N\times L}$ is the power-weighted delay steering matrix, whose $(n,\ell)$-th entry is given by
\begin{equation}
    [\mathbf{A}(\mathbf{p},\boldsymbol{\tau})]_{n,\ell}=\sqrt{p_n}e^{-j\omega_n\tau_\ell}.
    \label{eq:steering_matrix}
\end{equation}
For notational simplicity, we omit the explicit dependence of $\mathbf{A}$ on $\mathbf{p}$ and $\boldsymbol{\tau}$ whenever no ambiguity arises.

\subsection{CRB for Multi-Target Ranging}\label{sec:crb}

Since both the target delays and complex scattering coefficients are unknown, we define the parameter vector to be estimated as
\begin{equation}
    \boldsymbol{\theta}=[\boldsymbol{\tau}^T,\Re\{\boldsymbol{\beta}\}^T,\Im\{\boldsymbol{\beta}\}^T]^T\in\mathbb{R}^{3L}.
\end{equation}
Let $\boldsymbol{\mu}=\mathbf{A}\boldsymbol{\beta}$ denote the mean of the received signal in \eqref{eq:signal_model}. The $(k,\ell)$-th entry of the FIM~\cite{teacher} is given by
\begin{equation}
    [\mathbf{J}_{\boldsymbol{\theta}}]_{k,\ell}=\frac{2}{\sigma^2}\Re\left\{\left(\frac{\partial\boldsymbol{\mu}}{\partial\theta_k}\right)^H\frac{\partial\boldsymbol{\mu}}{\partial\theta_\ell}\right\},
    \label{eq:fim_definition}
\end{equation}
where $k,\ell=1,2,\ldots,3L$.

To compute the FIM, we define the delay derivative matrix $\mathbf{D}\in\mathbb{C}^{N\times L}$ as
\begin{equation}
    [\mathbf{D}]_{n,\ell}=\frac{\partial[\mathbf{A}]_{n,\ell}}{\partial\tau_\ell}=-j\omega_n\sqrt{p_n}e^{-j\omega_n\tau_\ell},
    \label{eq:derivative_matrix}
\end{equation}
and let $\mathbf{B}=\operatorname{diag}(\boldsymbol{\beta})$. The Jacobian of $\boldsymbol{\mu}$ with respect to $\boldsymbol{\theta}$ is then given by
\begin{equation}
    \frac{\partial\boldsymbol{\mu}}{\partial\boldsymbol{\theta}^T}=[\mathbf{D}\mathbf{B},\mathbf{A},j\mathbf{A}].
\end{equation}
Substituting the above expression into \eqref{eq:fim_definition} yields
\begin{equation}
    \mathbf{J}_{\boldsymbol{\theta}}=\frac{2}{\sigma^2}\Re\left\{[\mathbf{D}\mathbf{B},\mathbf{A},j\mathbf{A}]^H[\mathbf{D}\mathbf{B},\mathbf{A},j\mathbf{A}]\right\}.
    \label{eq:joint_fim}
\end{equation}

As we are interested in delay estimation, the complex scattering coefficients are treated as nuisance parameters. By taking the Schur complement of the corresponding FIM block in \eqref{eq:joint_fim}, the EFIM~\cite{shenwin} for delay estimation is obtained as
\begin{equation}
    \mathbf{J}_{\bm{\tau}}=\frac{2}{\sigma^2}\Re\left\{\mathbf{B}^H\mathbf{D}^H\mathbf{P}_{\mathbf{A}}^\perp\mathbf{D}\mathbf{B}\right\},
    \label{eq:efim}
\end{equation}
where
\begin{equation}
    \mathbf{P}_{\mathbf{A}}^\perp=\mathbf{I}_N-\mathbf{A}(\mathbf{A}^H\mathbf{A})^{-1}\mathbf{A}^H
    \label{eq:projection_matrix}
\end{equation}
is the orthogonal projector onto the orthogonal complement of the column space of $\mathbf{A}$.

The projection in \eqref{eq:efim} has a clear physical interpretation. Any component of the signal variation induced by a delay perturbation that lies in the column space of $\mathbf{A}$ can also be explained by a perturbation in the complex scattering coefficients. Hence, only the component orthogonal to this subspace provides independent information about the target delays.

For subsequent analysis, we define
\begin{equation}
    \mathbf{K}(\mathbf{p},\boldsymbol{\tau})=\mathbf{D}^H\mathbf{P}_{\mathbf{A}}^\perp\mathbf{D},
    \label{eq:effective_information}
\end{equation}
which depends only on the power allocation and target delays, but not on the complex scattering coefficients. The EFIM in \eqref{eq:efim} can thus be rewritten as
\begin{equation}
    \mathbf{J}_{\bm{\tau}}=\frac{2}{\sigma^2}\Re\left\{\mathbf{B}^H\mathbf{K}\mathbf{B}\right\}.
    \label{eq:efim_compact}
\end{equation}
Throughout this paper, we assume that $\mathbf{K}$ is positive definite for the power allocations and target geometries under consideration.

Under the regularity conditions of the CRB, the mean-squared error (MSE) matrix of any locally unbiased delay estimator $\hat{\boldsymbol{\tau}}$ satisfies
\begin{equation}
    \mathbb{E}\left[(\hat{\boldsymbol{\tau}}-\boldsymbol{\tau})(\hat{\boldsymbol{\tau}}-\boldsymbol{\tau})^T\right]\succeq \mathbf{J}_{\boldsymbol{\tau}}^{-1}.
    \label{eq:crb_matrix}
\end{equation}
To characterize the overall delay estimation accuracy across all targets, we define the sum of the delay CRBs as
\begin{align}
    f(\mathbf{p};\boldsymbol{\tau},\boldsymbol{\beta}):= \operatorname{tr}(\mathbf{J}_{\boldsymbol{\tau}}^{-1}) =\frac{\sigma^2}{2}\operatorname{tr}\left[\left(\Re\left\{\mathbf{B}^H\mathbf{K}\mathbf{B}\right\}\right)^{-1}\right].
    \label{eq:delay_crb}
\end{align}

It is evident from \eqref{eq:delay_crb} that the CRB depends on not only the power allocation but also the target delays and complex scattering coefficients. Unlike the single-target case, where the CRB is inversely proportional to the squared magnitude of the scattering coefficient, both the magnitudes and phases of the scattering coefficients affect the multi-target CRB in general. Such coupling between the unknown target parameters and the power allocation poses a significant challenge to CRB optimization.

\subsection{Problem Formulation}\label{sec:formulation}

Our objective is to optimize the subcarrier power allocation to minimize the sum of the delay CRBs over all targets. Under a total transmit power budget $P$ and individual subcarrier power constraints, the feasible set of $\mathbf{p}$ is given by
\begin{equation}
    \mathcal{P}=\left\{\mathbf{p}\in\mathbb{R}^{N}:\mathbf{1}^T\mathbf{p}=P,\ p_{\min}\leq p_n\leq p_{\max},\ \forall n\right\},
    \label{eq:power_constraints}
\end{equation}
where $p_{\min}$ and $p_{\max}$ denote the minimum and maximum allowable power per subcarrier, respectively. The CRB minimization problem can thus be formulated as
\begin{equation}
    \min_{\mathbf{p}\in\mathcal{P}}\ f(\mathbf{p};\boldsymbol{\tau},\boldsymbol{\beta}).
    \label{prob:oracle}
\end{equation}

As can be seen from \eqref{eq:delay_crb}, solving \eqref{prob:oracle} generally requires knowledge of the ground truth of the target delays $\boldsymbol{\tau}$ and complex scattering coefficients $\boldsymbol{\beta}$, which are precisely the parameters to be estimated. We refer to the optimal power allocation obtained with perfect knowledge of these parameters as the oracle design, which serves as a performance benchmark throughout this paper.

An alternative approach is to optimize the BCRB by treating $\boldsymbol{\tau}$ and $\boldsymbol{\beta}$ as random parameters with known prior distributions. While this avoids the need for knowledge of the ground truth, accurate prior distributions of the target parameters are themselves difficult to acquire in practice. It is therefore desirable to achieve near-oracle CRB performance without requiring either the ground truth or the prior distributions of the target parameters. To this end, we assume that only the following limited prior information about the sensing scene is available at the transmitter:
\begin{itemize}
    \item The number of targets, $L$.
    \item The lower and upper bounds on the adjacent target delay spacings, denoted by $\Delta_{\min}$ and $\Delta_{\max}$, respectively.
    \item The lower and upper bounds on the total delay span of the targets, denoted by $\Gamma_{\min}$ and $\Gamma_{\max}$, respectively.
\end{itemize}
Accordingly, the set of possible target delay vectors is characterized by
\begin{equation}
    \mathcal{T}=\left\{\boldsymbol{\tau}\in\mathbb{R}^{L}:
    \begin{aligned}
        &\Delta_{\min}\leq\tau_{\ell+1}-\tau_\ell\leq\Delta_{\max},\\
        &\qquad\qquad\quad \ell=1,\ldots,L-1,\\
        &\Gamma_{\min}\leq\tau_L-\tau_1\leq\Gamma_{\max}
    \end{aligned}
    \right\},
    \label{eq:geometry_set}
\end{equation}
where the delays lie within the unambiguous delay interval specified in Section~\ref{sec:signal}.

Note that the above assumptions provide only coarse information about the relative target geometry, with no prior information on the complex scattering coefficients. Our objective is to approach the optimal CRB performance of \eqref{prob:oracle} using such limited prior information. As a first step, in the following section, we exploit the structure of \eqref{eq:delay_crb} to establish a CRB optimization criterion independent of the unknown scattering coefficients.

\section{Multi-Target CRB Analysis With Unknown Scattering Coefficients}\label{sec:analysis}

As discussed in the previous section, the main difficulty in solving \eqref{prob:oracle} lies in its dependence on the unknown target delays and complex scattering coefficients. In this section, we exploit the structure of the multi-target CRB to establish an optimization criterion independent of the scattering coefficients and characterize its tightness. We further analyze the two-target case to provide insights into the impact of subcarrier power allocation on multi-target ranging accuracy.

\subsection{Scattering-Coefficient-Independent CRB Criterion}\label{sec:criterion}

The main difficulty in optimizing \eqref{eq:delay_crb} is that the unknown scattering coefficients are coupled with the power allocation and target delays through the matrix inverse. To resolve this issue, we first introduce the following matrix inequality.

\begin{lemma}\label{lem:matrix_inequality}
For any Hermitian positive definite matrix $\mathbf{H}$, we have
\begin{equation}
    \left(\Re\{\mathbf{H}\}\right)^{-1}\preceq\Re\{\mathbf{H}^{-1}\},
    \label{eq:matrix_inequality}
\end{equation}
where equality holds if and only if $\mathbf{H}$ is real.
\end{lemma}

\begin{proof}
Since $\Re\{\mathbf{H}\}=(\mathbf{H}+\mathbf{H}^*)/2$, it follows from the operator convexity of matrix inversion that
\begingroup\thickmuskip=2.75mu
\begin{align}
    \left(\Re\{\mathbf{H}\}\right)^{-1}
    =\left(\frac{\mathbf{H}+\mathbf{H}^*}{2}\right)^{-1}\preceq\frac{\mathbf{H}^{-1}+(\mathbf{H}^*)^{-1}}{2}=\Re\{\mathbf{H}^{-1}\}.
\end{align}\endgroup
To establish the equality condition, let $\mathbf{H}=\mathbf{X}+j\mathbf{Y}$, where $\mathbf{X}$ is real symmetric positive definite and $\mathbf{Y}$ is real skew-symmetric. By the block matrix inversion formula applied to the real-valued representation of $\mathbf{H}$, we have
\begin{equation}
    \Re\{\mathbf{H}^{-1}\}=(\mathbf{X}+\mathbf{Y}\mathbf{X}^{-1}\mathbf{Y})^{-1}.
\end{equation}
Since $\mathbf{X}\succ\mathbf{0}$, equality in \eqref{eq:matrix_inequality} holds if and only if $\mathbf{Y}\mathbf{X}^{-1}\mathbf{Y}=-\mathbf{Y}^T\mathbf{X}^{-1}\mathbf{Y}=\mathbf{0}$, which is equivalent to $\mathbf{Y}=\mathbf{0}$.
\end{proof}

Based on Lemma~\ref{lem:matrix_inequality}, we establish the following upper bound on the multi-target delay CRB.

\begin{theorem}\label{thm:crb_upper_bound}
Let $\rho_{\min}=\min_{\ell}|\beta_\ell|$ denote the minimum magnitude of the target scattering coefficients. For any $\mathbf{K}\succ\mathbf{0}$ and $\rho_{\min}>0$, the sum of the delay CRBs in \eqref{eq:delay_crb} is upper bounded by
\begin{equation}
    f(\mathbf{p};\boldsymbol{\tau},\boldsymbol{\beta})\leq\frac{\sigma^2}{2\rho_{\min}^2}\operatorname{tr}(\mathbf{K}^{-1}),
    \label{eq:crb_upper_bound}
\end{equation}
where equality holds if and only if $|\beta_1|=|\beta_2|=\cdots=|\beta_L|$ and $\mathbf{B}^H\mathbf{K}\mathbf{B}$ is real.
\end{theorem}

\begin{proof}
Applying Lemma~\ref{lem:matrix_inequality} to \eqref{eq:delay_crb} yields
\begingroup\thickmuskip=2.75mu
\begin{align}
    &f(\mathbf{p};\boldsymbol{\tau},\boldsymbol{\beta})
    =\frac{\sigma^2}{2}\operatorname{tr}\left[\left(\Re\{\mathbf{B}^H\mathbf{K}\mathbf{B}\}\right)^{-1}\right]\leq\frac{\sigma^2}{2}\operatorname{tr}\left[(\mathbf{B}^H\mathbf{K}\mathbf{B})^{-1}\right]\notag\\
    &=\frac{\sigma^2}{2}\operatorname{tr}\left[\mathbf{K}^{-1}(\mathbf{B}^H\mathbf{B})^{-1}\right]=\frac{\sigma^2}{2}\sum_{\ell=1}^{L}\frac{[\mathbf{K}^{-1}]_{\ell,\ell}}{|\beta_\ell|^2},
    \label{eq:phase_independent_bound}
\end{align}\endgroup
where the inequality holds with equality if and only if $\mathbf{B}^H\mathbf{K}\mathbf{B}$ is real. Note that \eqref{eq:phase_independent_bound} is already independent of the phases of the scattering coefficients. Moreover, since $\mathbf{K}\succ\mathbf{0}$, all diagonal entries of $\mathbf{K}^{-1}$ are strictly positive. It follows that
\begin{align}
    f(\mathbf{p};\boldsymbol{\tau},\boldsymbol{\beta})
    &\leq\frac{\sigma^2}{2}\sum_{\ell=1}^{L}\frac{[\mathbf{K}^{-1}]_{\ell,\ell}}{|\beta_\ell|^2}\leq\frac{\sigma^2}{2\rho_{\min}^2}\operatorname{tr}(\mathbf{K}^{-1}),
\end{align}
where the second inequality holds with equality if and only if $|\beta_\ell|=\rho_{\min}$ for all $\ell$. Combining the equality conditions of the two inequalities completes the proof.
\end{proof}

Theorem~\ref{thm:crb_upper_bound} suggests that the dependence of CRB optimization on the unknown scattering coefficients can be circumvented by minimizing its upper bound. In particular, since $\sigma^2/(2\rho_{\min}^2)$ is independent of the power allocation, we define
\begin{equation}
    g(\mathbf{p};\boldsymbol{\tau}):=\operatorname{tr}\left(\mathbf{K}^{-1}(\mathbf{p},\boldsymbol{\tau})\right)
    \label{eq:crb_criterion}
\end{equation}
as the new CRB optimization criterion. Unlike the original objective function $f(\mathbf{p};\boldsymbol{\tau},\boldsymbol{\beta})$, minimizing $g(\mathbf{p};\boldsymbol{\tau})$ requires no prior information on the scattering coefficients, including their magnitudes, phases, or probability distributions. In other words, although the actual delay CRB depends on the scattering coefficients, such dependence can be eliminated from the optimization of its upper bound.

The effectiveness of the proposed criterion, however, depends on the tightness of the upper bound in \eqref{eq:crb_upper_bound}. In the following subsection, we show that this bound is attainable under symmetric subcarrier power allocation and establish its relationship with the worst-case CRB.

\subsection{Tightness of the CRB Upper Bound}\label{sec:tightness}

To assess the tightness of the upper bound in \eqref{eq:crb_upper_bound}, we first investigate the structure of $\mathbf{K}$ under symmetric subcarrier power allocation. For $m=0,1,2$, define the power-weighted frequency correlation function as
\begin{equation}
    C_m(\delta)=\sum_{n=1}^{N}p_n\omega_n^m e^{-j\omega_n\delta},
    \label{eq:correlation_function}
\end{equation}
where $\delta$ denotes the delay difference between two target echoes. Note that $C_0(\delta)$ is the ACF associated with the subcarrier power spectrum, while $C_1(\delta)$ and $C_2(\delta)$ are related to its first- and second-order derivatives, respectively, as
\begin{equation}
    C_1(\delta)=jC_0'(\delta),\quad C_2(\delta)=-C_0''(\delta).
    \label{eq:acf_derivatives}
\end{equation}
Accordingly, we define the correlation matrices $\mathbf{C}_m\in\mathbb{C}^{L\times L}$ with entries given by
\begin{equation}
    [\mathbf{C}_m]_{k,\ell}=C_m(\tau_\ell-\tau_k).
    \label{eq:correlation_matrix}
\end{equation}
From the definitions of $\mathbf{A}$ and $\mathbf{D}$ in \eqref{eq:steering_matrix} and \eqref{eq:derivative_matrix}, respectively, it follows that
\begin{equation}
    \mathbf{A}^H\mathbf{A}=\mathbf{C}_0,\quad \mathbf{A}^H\mathbf{D}=-j\mathbf{C}_1,\quad \mathbf{D}^H\mathbf{D}=\mathbf{C}_2.
    \label{eq:correlation_relationship}
\end{equation}
Substituting \eqref{eq:correlation_relationship} into \eqref{eq:effective_information} yields
\begin{align}
    \mathbf{K}
    &=\mathbf{D}^H\mathbf{D}-\mathbf{D}^H\mathbf{A}(\mathbf{A}^H\mathbf{A})^{-1}\mathbf{A}^H\mathbf{D}\notag\\
    &=\mathbf{C}_2-\mathbf{C}_1^H\mathbf{C}_0^{-1}\mathbf{C}_1.
    \label{eq:K_correlation}
\end{align}

Consider a power allocation that is symmetric about the center of the occupied frequency band, i.e.,
\begin{equation}
    p_n=p_{N+1-n},\quad n=1,\ldots,N.
    \label{eq:symmetric_power}
\end{equation}
Since $\omega_n=-\omega_{N+1-n}$, pairing the subcarriers with opposite frequencies in \eqref{eq:correlation_function} yields
\begin{equation}
    C_m^*(\delta)=(-1)^m C_m(\delta).
\end{equation}
Hence, $\mathbf{C}_0$ and $\mathbf{C}_2$ are real symmetric matrices, while $\mathbf{C}_1$ is purely imaginary. It follows directly from \eqref{eq:K_correlation} that $\mathbf{K}$ is real symmetric. This property allows us to establish the following result.

\begin{corollary}\label{cor:worst_case_phase}
For any symmetric power allocation satisfying \eqref{eq:symmetric_power}, the worst-case delay CRB over all possible scattering phases is given by
\begin{equation}
    \max_{\arg(\boldsymbol{\beta})}f(\mathbf{p};\boldsymbol{\tau},\boldsymbol{\beta})=\frac{\sigma^2}{2}\sum_{\ell=1}^{L}\frac{[\mathbf{K}^{-1}]_{\ell,\ell}}{|\beta_\ell|^2}.
    \label{eq:worst_case_phase_crb}
\end{equation}
In particular, if all targets have identical scattering magnitudes, i.e., $|\beta_\ell|=\rho$ for all $\ell$, then
\begin{equation}
    \max_{\arg(\boldsymbol{\beta})}f(\mathbf{p};\boldsymbol{\tau},\boldsymbol{\beta})=\frac{\sigma^2}{2\rho^2}g(\mathbf{p};\boldsymbol{\tau}).
    \label{eq:equal_magnitude_crb}
\end{equation}
\end{corollary}

\begin{proof}
Since $\mathbf{K}$ is real under symmetric power allocation, choosing identical scattering phases, i.e., $\arg(\beta_1)=\arg(\beta_2)=\cdots=\arg(\beta_L)$, yields
\begin{equation}
    [\mathbf{B}^H\mathbf{K}\mathbf{B}]_{k,\ell}=|\beta_k||\beta_\ell|[\mathbf{K}]_{k,\ell}\in\mathbb{R}.
\end{equation}
According to Lemma~\ref{lem:matrix_inequality}, the upper bound in \eqref{eq:phase_independent_bound} is attained in this case, which proves \eqref{eq:worst_case_phase_crb}. When all scattering magnitudes are identical, \eqref{eq:equal_magnitude_crb} follows immediately from the definition of $g$ in \eqref{eq:crb_criterion}.
\end{proof}

Corollary~\ref{cor:worst_case_phase} shows that the upper bound in \eqref{eq:phase_independent_bound} is the exact worst-case phase CRB under symmetric power allocation. Moreover, by allowing both the magnitudes and phases of the scattering coefficients to vary, we obtain
\begin{equation}
    \sup_{\boldsymbol{\beta}\in\mathbb{C}^L}\frac{2\rho_{\min}^2}{\sigma^2}f(\mathbf{p};\boldsymbol{\tau},\boldsymbol{\beta})=g(\mathbf{p};\boldsymbol{\tau}).
    \label{eq:normalized_worst_case_crb}
\end{equation}
Therefore, the proposed criterion $g(\mathbf{p};\boldsymbol{\tau})$ characterizes the exact worst-case normalized CRB over all possible non-zero complex scattering coefficients under symmetric power allocation, without requiring any prior information on their magnitudes or phases. As will be shown in Section~\ref{sec:robust}, restricting the power allocation to be symmetric does not incur any optimality loss in minimizing the proposed criterion.

\subsection{Special Case: Two-Target Ranging}\label{sec:two}

To gain further insights into the proposed CRB optimization criterion, we consider the special case of two targets, i.e., $L=2$, with a delay separation of $\Delta=\tau_2-\tau_1$. Throughout this subsection, we focus on symmetric subcarrier power allocation, whose optimality in minimizing \eqref{eq:crb_criterion} will be established in Section~\ref{sec:robust}.

\subsubsection{Closed-Form CRB Expression}\label{sec:two-crb}

For two targets, the matrix $\mathbf{K}$ under symmetric power allocation takes the form
\begin{equation}
    \mathbf{K}=\begin{bmatrix} q & r\\ r & q \end{bmatrix},
    \label{eq:two_target_K}
\end{equation}
where $q,r\in\mathbb{R}$ and $q>|r|$ due to the positive definiteness of $\mathbf{K}$. Let $\mathbf{d}_\ell$ denote the $\ell$-th column of $\mathbf{D}$. According to \eqref{eq:effective_information}, we have
\begin{align}
    q=\|\mathbf{P}_{\mathbf{A}}^\perp\mathbf{d}_1\|_2^2=\|\mathbf{P}_{\mathbf{A}}^\perp\mathbf{d}_2\|_2^2,\quad r=\mathbf{d}_1^H\mathbf{P}_{\mathbf{A}}^\perp\mathbf{d}_2.
\end{align}
Physically, $q$ represents the delay derivative energy retained for each target after eliminating the unknown scattering coefficients, whereas $r$ is the inner product between the effective delay derivative vectors of the two targets. Accordingly, $|r|/q$ represents the magnitude of their normalized correlation and quantifies the degree of inter-target information coupling.

By substituting the correlation matrices for $L=2$ into \eqref{eq:K_correlation} and noting that $C_0(0)=P$ and $C_1(0)=0$, we obtain
\begin{align}
    q&=C_2(0)-\frac{P|C_1(\Delta)|^2}{P^2-C_0^2(\Delta)},\label{eq:two_target_q}\\
    r&=C_2(\Delta)-\frac{C_0(\Delta)|C_1(\Delta)|^2}{P^2-C_0^2(\Delta)}.\label{eq:two_target_r}
\end{align}
To interpret these expressions, we define the RMS bandwidth associated with the subcarrier power spectrum as
\begin{equation}
    B_{\mathrm{rms}}=\frac{1}{2\pi}\sqrt{\frac{\sum_{n=1}^{N}p_n\omega_n^2}{P}-\left(\frac{\sum_{n=1}^{N}p_n\omega_n}{P}\right)^2}.
    \label{eq:rms_bandwidth}
\end{equation}
Under symmetric power allocation, the power-weighted mean frequency is zero, and thus
\begin{equation}
    C_2(0)=\sum_{n=1}^{N}p_n\omega_n^2=4\pi^2PB_{\mathrm{rms}}^2.
    \label{eq:bandwidth_energy}
\end{equation}
Hence, the original delay derivative energy increases linearly with the squared RMS bandwidth. The second term in \eqref{eq:two_target_q}, however, represents the portion of this energy lost due to the unknown scattering coefficients. Similarly, \eqref{eq:two_target_r} characterizes how the correlation between the original delay derivatives is modified by the elimination of the scattering coefficients.

Let $\phi=\arg(\beta_2)-\arg(\beta_1)$ denote the relative phase between the two scattering coefficients. According to \eqref{eq:efim_compact}, the EFIM for the two target delays is given by
\begin{equation}
    \mathbf{J}_{\bm{\tau}}=\frac{2}{\sigma^2}\begin{bmatrix} |\beta_1|^2q & |\beta_1\beta_2|r\cos\phi\\ |\beta_1\beta_2|r\cos\phi & |\beta_2|^2q \end{bmatrix}.
\end{equation}
Taking the trace of its inverse yields the sum of the delay CRBs as
\begin{equation}
    f=\frac{\sigma^2}{2}\left(\frac{1}{|\beta_1|^2}+\frac{1}{|\beta_2|^2}\right)\frac{q}{q^2-r^2\cos^2\phi}.
    \label{eq:two_target_crb}
\end{equation}
Meanwhile, the proposed CRB optimization criterion in \eqref{eq:crb_criterion} reduces to
\begin{equation}
    g=\operatorname{tr}(\mathbf{K}^{-1})=\frac{2q}{q^2-r^2}.
    \label{eq:two_target_criterion}
\end{equation}

\subsubsection{Worst-Case Phase CRB and Its Tightness}\label{sec:phase}

From \eqref{eq:two_target_crb}, it is readily seen that the worst-case CRB is attained when $\phi=0$ or $\pi$. Together with \eqref{eq:two_target_criterion}, this leads to the following corollary.

\begin{corollary}\label{cor:two_target_worst_case}
Under symmetric power allocation, the worst-case two-target delay CRB over all possible scattering phases is given by
\begin{equation}
    \max_{\phi}f=\frac{\sigma^2}{4}\left(\frac{1}{|\beta_1|^2}+\frac{1}{|\beta_2|^2}\right)g.
    \label{eq:two_target_worst_case}
\end{equation}
Consequently, minimizing $g$ is equivalent to minimizing the worst-case phase CRB, irrespective of the scattering magnitudes.
\end{corollary}

Unlike the general multi-target case, the equivalence in Corollary~\ref{cor:two_target_worst_case} does not require identical scattering magnitudes. Owing to the identical diagonal entries of $\mathbf{K}^{-1}$ in the two-target case, the dependence of the worst-case phase CRB on the scattering magnitudes can be exactly separated from the power allocation.

To quantify the tightness of the worst-case phase CRB as an upper bound on the actual CRB, we divide \eqref{eq:two_target_crb} by \eqref{eq:two_target_worst_case}, yielding
\begin{equation}
    \frac{f}{\max_{\phi}f}=\frac{1-r^2/q^2}{1-(r^2/q^2)\cos^2\phi}.
    \label{eq:two_target_crb_ratio}
\end{equation}
It follows that
\begin{equation}
    1-\frac{r^2}{q^2}\leq\frac{f}{\max_{\phi}f}\leq 1.
    \label{eq:two_target_tightness}
\end{equation}
The relative gap between the actual CRB and its worst-case phase value, normalized by the latter, is thus upper bounded by $r^2/q^2$, irrespective of the scattering magnitudes and phases. In particular, when $|r|/q\ll 1$, the worst-case phase CRB remains tight for arbitrary scattering phases.

To further illustrate this property, suppose that the relative scattering phase is uniformly distributed over $[-\pi,\pi)$. For fixed scattering magnitudes, averaging \eqref{eq:two_target_crb} over $\phi$ yields
\begin{align}
    \mathbb{E}_{\phi}[f]
    &=\frac{\sigma^2}{4\pi}\sum_{\ell=1}^{2}\frac{1}{|\beta_\ell|^2}\int_{-\pi}^{\pi}\frac{q}{q^2-r^2\cos^2\phi}\,\mathrm{d}\phi\notag\\
    &=\frac{\sigma^2}{\pi}\sum_{\ell=1}^{2}\frac{1}{|\beta_\ell|^2}\int_0^{\pi/2}\frac{q}{q^2-r^2\cos^2\phi}\,\mathrm{d}\phi\notag\\
    &\overset{(a)}{=}\frac{\sigma^2}{\pi}\sum_{\ell=1}^{2}\frac{1}{|\beta_\ell|^2}\int_0^\infty\frac{q}{q^2t^2+q^2-r^2}\,\mathrm{d}t\notag\\
    &=\frac{\sigma^2}{2\sqrt{q^2-r^2}}\left(\frac{1}{|\beta_1|^2}+\frac{1}{|\beta_2|^2}\right),
    \label{eq:two_target_average_crb}
\end{align}
where $(a)$ follows from the substitution $t=\tan\phi$, with $\cos^2\phi=1/(1+t^2)$ and $\mathrm{d}\phi=\mathrm{d}t/(1+t^2)$. The ratio between the average CRB and the worst-case phase CRB is therefore given by
\begin{align}
    \frac{\mathbb{E}_{\phi}[f]}{\max_{\phi}f}=\sqrt{1-\frac{r^2}{q^2}}=1-\frac{r^2}{2q^2}+\mathcal{O}\left(\frac{r^4}{q^4}\right).
    \label{eq:two_target_average_ratio}
\end{align}
Hence, the relative gap between the average and worst-case phase CRBs decreases quadratically with the normalized inter-target information coupling $|r|/q$. This suggests that the worst-case phase CRB is a particularly meaningful design criterion when the information coupling between targets is weak. Note that the uniform phase distribution is assumed here only to assess the tightness of the bound and is not required by the proposed power allocation design.

\subsubsection{Implications for Power Allocation}\label{sec:implications}

We first consider the single-target case, where the delay CRB is given by
\begin{equation}
    f=\frac{\sigma^2}{8\pi^2|\beta_1|^2PB_{\mathrm{rms}}^2}.
    \label{eq:single_target_crb}
\end{equation}
Recall from \eqref{eq:acf_derivatives} and \eqref{eq:bandwidth_energy} that
\begin{equation}
    B_{\mathrm{rms}}^2=-\frac{C_0''(0)}{4\pi^2P}.
\end{equation}
Hence, maximizing the RMS bandwidth is equivalent to increasing the magnitude of ACF curvature at the mainlobe peak, thereby improving local ranging accuracy. Under the power constraints in \eqref{eq:power_constraints}, maximizing the RMS bandwidth amounts to allocating power preferentially to the subcarriers farthest from the band center, a strategy we refer to as \textit{edge allocation}. In the absence of individual subcarrier power constraints, edge allocation reduces to the well-known two-tone signaling scheme, where the total transmit power is equally distributed between the two outermost subcarriers ~\cite{graff}.

For two targets, substituting \eqref{eq:two_target_q} into \eqref{eq:two_target_criterion} and exploiting \eqref{eq:acf_derivatives} yields
\begin{equation}
    g=\frac{2}{4\pi^2PB_{\mathrm{rms}}^2-\frac{P|C_0'(\Delta)|^2}{P^2-C_0^2(\Delta)}}\frac{1}{1-r^2/q^2},
    \label{eq:energy_coupling}
\end{equation}
where
\begin{equation}
    r=-C_0''(\Delta)-\frac{C_0(\Delta)|C_0'(\Delta)|^2}{P^2-C_0^2(\Delta)}.
\end{equation}
These expressions reveal the distinct roles of the ACF mainlobe and sidelobes in multi-target ranging. While a sharper mainlobe provides a larger RMS bandwidth and hence more delay information, a higher ACF sidelobe at the target separation amplifies the information loss caused by a non-zero ACF slope. Moreover, the curvature of the ACF sidelobe at the target separation affects the coupling between the delay estimates.

Consider, in particular, the case where the target separation coincides with a sidelobe extremum, i.e., $C_0'(\Delta)=0$. In this case, \eqref{eq:energy_coupling} reduces to
\begin{equation}
    g=\frac{2}{-C_0''(0)}\frac{1}{1-\left(\frac{C_0''(\Delta)}{C_0''(0)}\right)^2}.
    \label{eq:sidelobe_curvature}
\end{equation}
Interestingly, the coupling penalty is determined by the relative curvatures of the sidelobe and mainlobe rather than their relative heights. A sharper mainlobe is therefore beneficial, whereas a sharper sidelobe at the target separation leads to stronger information coupling for a given mainlobe curvature. Furthermore, even a zero ranging sidelobe does not necessarily eliminate information loss or coupling, since the corresponding ACF derivatives may be non-zero.

For two well-separated targets, where the ACF and its derivatives at $\Delta$ are negligible relative to their respective energy scales, we have $g\approx 1/(2\pi^2PB_{\mathrm{rms}}^2)$. If these conditions hold under edge allocation, then this allocation remains near-optimal. Otherwise, the benefit of increasing the RMS bandwidth may be offset by information loss and inter-target coupling.

\paperremark{rem:spectrum} These observations extend to the general multi-target case, where the structure of $\mathbf{K}$ in \eqref{eq:K_correlation} is determined by the ACF and its derivatives at all pairwise delay differences. In particular, since
\begin{equation}
    g(\mathbf{p};\boldsymbol{\tau})=\sum_{\ell=1}^{L}\frac{1}{\lambda_\ell(\mathbf{K})},
\end{equation}
where $\lambda_\ell(\mathbf{K})$ denotes the $\ell$-th eigenvalue of $\mathbf{K}$, CRB optimization is particularly sensitive to the small eigenvalues of $\mathbf{K}$. Optimal power allocation therefore requires shaping not only the ACF mainlobe and sidelobes but also their slopes and curvatures according to the relative target geometry. As the exact geometry is generally unknown, we develop a robust power allocation method based on limited geometry information in the following section.

\section{Robust Power Allocation With Limited Prior Information}\label{sec:robust}

The CRB optimization criterion established in Section~\ref{sec:analysis} eliminates the need for knowledge of the complex scattering coefficients but still depends on the unknown target delays. In this section, we formulate a robust power allocation problem using only coarse information about the relative target geometry. We show that symmetric power allocation can be imposed without loss of optimality, establish the equivalence to worst-case normalized CRB minimization, and develop a convex optimization framework for solving the resulting problem.

\subsection{Robust Problem Formulation}\label{sec:range}

Although the criterion $g(\mathbf{p};\boldsymbol{\tau})$ in \eqref{eq:crb_criterion} is independent of the scattering coefficients, it still depends on the target delays. Nevertheless, it follows from \eqref{eq:correlation_matrix} and \eqref{eq:K_correlation} that $\mathbf{K}$ depends on $\boldsymbol{\tau}$ only through the pairwise delay differences. Hence, for any common delay offset $\tau_0$, we have
\begin{equation}
    \mathbf{K}(\mathbf{p},\boldsymbol{\tau}+\tau_0\mathbf{1})=\mathbf{K}(\mathbf{p},\boldsymbol{\tau}),
\end{equation}
which implies that
\begin{equation}
    g(\mathbf{p};\boldsymbol{\tau}+\tau_0\mathbf{1})=g(\mathbf{p};\boldsymbol{\tau}).
    \label{eq:translation_invariance}
\end{equation}
This translation invariance indicates that knowledge of the absolute target delays is unnecessary for power allocation. Without loss of generality, we can therefore set $\tau_1=0$ for the purpose of waveform optimization and reduce the uncertainty set in \eqref{eq:geometry_set} to
\begin{equation}
    \mathcal{T}_0=\left\{\boldsymbol{\tau}-\tau_1\mathbf{1}:\boldsymbol{\tau}\in\mathcal{T}\right\}.
    \label{eq:relative_geometry_set}
\end{equation}

Since the exact relative target geometry is also unknown, we seek a power allocation that minimizes the worst-case value of the proposed CRB criterion over $\mathcal{T}_0$. Accordingly, the robust power allocation problem is formulated as
\begin{equation}
    \min_{\mathbf{p}\in\mathcal{P}}\ \sup_{\boldsymbol{\tau}\in\mathcal{T}_0}g(\mathbf{p};\boldsymbol{\tau}).
    \label{prob:robust}
\end{equation}
Unlike the oracle problem in \eqref{prob:oracle}, solving \eqref{prob:robust} requires only the number of targets and bounds on their relative delay spacings and total delay span, without knowledge of the exact target parameters or their prior distributions. In the following, we show that symmetric power allocation can be imposed without loss of optimality in \eqref{prob:robust}, thereby establishing its equivalence to worst-case normalized CRB minimization.

\subsection{Optimality of Symmetric Power Allocation}\label{sec:symmetric}

Before solving \eqref{prob:robust}, we first examine its convexity. Consider the block matrix
\begin{equation}
    \mathbf{M}=\begin{bmatrix} \mathbf{C}_0 & \mathbf{C}_1\\ \mathbf{C}_1 & \mathbf{C}_2 \end{bmatrix},
    \label{eq:block_information}
\end{equation}
where we have used the fact that $\mathbf{C}_1$ is Hermitian. It follows from \eqref{eq:K_correlation} and the block matrix inversion formula that $\mathbf{K}^{-1}$ is the lower-right $L\times L$ block of $\mathbf{M}^{-1}$. Since $\mathbf{M}$ is affine in $\mathbf{p}$ and matrix inversion is operator convex over the positive definite cone, $g(\mathbf{p};\boldsymbol{\tau})=\operatorname{tr}(\mathbf{K}^{-1})$ is convex in $\mathbf{p}$ for any given $\boldsymbol{\tau}$. Moreover, the pointwise supremum of convex functions is convex, and hence \eqref{prob:robust} is a convex optimization problem.

We next show that symmetric power allocation can be imposed without loss of optimality in \eqref{prob:robust}. Together with \eqref{eq:normalized_worst_case_crb}, this establishes the equivalence between the proposed robust design and worst-case normalized CRB minimization.

\begin{proposition}\label{prop:symmetric_optimality}
There exists an optimal solution to \eqref{prob:robust} satisfying $p_n=p_{N+1-n}$ for all $n$. Moreover,
\begin{align}
    &\min_{\mathbf{p}\in\mathcal{P}}\sup_{\boldsymbol{\tau}\in\mathcal{T}_0}g(\mathbf{p};\boldsymbol{\tau})=\min_{\mathbf{p}\in\mathcal{P}}\sup_{\substack{\boldsymbol{\tau}\in\mathcal{T}_0\\\boldsymbol{\beta}\in\mathbb{C}^L}}\frac{2\rho_{\min}^2}{\sigma^2}f(\mathbf{p};\boldsymbol{\tau},\boldsymbol{\beta}).
    \label{eq:minimax_equivalence}
\end{align}
\end{proposition}

\begin{proof}
See Appendix~\ref{proof_prop_1}.
\end{proof}

Proposition~\ref{prop:symmetric_optimality} shows that the proposed robust design is not merely an upper-bound minimization approach but is exactly equivalent to minimizing the worst-case normalized CRB over all admissible target delays and nonzero complex scattering coefficients. Moreover, imposing symmetric power allocation reduces the number of independent power variables from $N$ to $N/2$ without sacrificing optimality.

\subsection{SDP Reformulation and Numerical Solver}\label{sec:sdp}

Although \eqref{prob:robust} is convex, its objective involves the supremum of $g(\mathbf{p};\boldsymbol{\tau})$ over a continuous uncertainty set. To obtain a tractable formulation, we discretize $\mathcal{T}_0$ into a finite set of candidate geometries, denoted by
\begin{equation}
    \mathcal{T}_Q=\{\boldsymbol{\tau}^{(1)},\boldsymbol{\tau}^{(2)},\ldots,\boldsymbol{\tau}^{(Q)}\}\subseteq\mathcal{T}_0.
    \label{eq:discrete_geometry_set}
\end{equation}
Specifically, we sample each adjacent delay spacing over $[\Delta_{\min},\Delta_{\max}]$, construct all possible combinations of the sampled spacings, and retain those satisfying the total delay span constraint in \eqref{eq:geometry_set}. Since the first target delay is fixed at zero, each combination uniquely determines a candidate delay vector. The continuous robust optimization problem in \eqref{prob:robust} is then approximated by
\begin{equation}
    \min_{\mathbf{p}\in\mathcal{P}}\ \max_{1\leq q\leq Q}\ g(\mathbf{p};\boldsymbol{\tau}^{(q)}).
    \label{prob:discrete_robust}
\end{equation}

\subsubsection{Equivalent SDP Formulation}\label{sec:schur}

To reformulate \eqref{prob:discrete_robust} as an SDP, we introduce an auxiliary scalar $t$ and rewrite the problem in its epigraph form as
\begin{align}
    \min_{\mathbf{p}\in\mathcal{P},t}\quad &t\notag\\
    \mathrm{s.t.}\quad &\operatorname{tr}\left((\mathbf{K}^{(q)})^{-1}\right)\leq t,\quad \forall q,
    \label{prob:robust_epigraph}
\end{align}
where $\mathbf{K}^{(q)}=\mathbf{K}(\mathbf{p},\boldsymbol{\tau}^{(q)})$. Recall from \eqref{eq:K_correlation} that
\begin{equation}
    \mathbf{K}^{(q)}=\mathbf{C}_2^{(q)}-\mathbf{C}_1^{(q)}(\mathbf{C}_0^{(q)})^{-1}\mathbf{C}_1^{(q)},
\end{equation}
where $\mathbf{C}_m^{(q)}=\mathbf{C}_m(\mathbf{p},\boldsymbol{\tau}^{(q)})$ is affine in $\mathbf{p}$ for any given $\boldsymbol{\tau}^{(q)}$.

By introducing an auxiliary Hermitian matrix $\mathbf{T}_q\in\mathbb{C}^{L\times L}$ and applying the Schur complement, we have
\begin{align}
    \begin{bmatrix}
        \mathbf{C}_0^{(q)} & \mathbf{C}_1^{(q)} & \mathbf{0}\\
        \mathbf{C}_1^{(q)} & \mathbf{C}_2^{(q)} & \mathbf{I}_L\\
        \mathbf{0} & \mathbf{I}_L & \mathbf{T}_q
    \end{bmatrix}\succeq\mathbf{0}
    &\Longleftrightarrow
    \begin{bmatrix}
        \mathbf{K}^{(q)} & \mathbf{I}_L\\
        \mathbf{I}_L & \mathbf{T}_q
    \end{bmatrix}\succeq\mathbf{0}\notag\\
    &\Longleftrightarrow\mathbf{T}_q\succeq(\mathbf{K}^{(q)})^{-1},
    \label{eq:schur_equivalence}
\end{align}
where we have used the positive definiteness of $\mathbf{C}_0^{(q)}$ and $\mathbf{K}^{(q)}$. Accordingly, by exploiting Proposition~\ref{prop:symmetric_optimality}, problem \eqref{prob:robust_epigraph} can be equivalently formulated as
\begin{align}
    \min_{\mathbf{p}\in\mathcal{P},t,\{\mathbf{T}_q\}_{q=1}^{Q}}\quad &t\notag\\
    \mathrm{s.t.}\quad &
    \begin{bmatrix}
        \mathbf{C}_0^{(q)} & \mathbf{C}_1^{(q)} & \mathbf{0}\\
        \mathbf{C}_1^{(q)} & \mathbf{C}_2^{(q)} & \mathbf{I}_L\\
        \mathbf{0} & \mathbf{I}_L & \mathbf{T}_q
    \end{bmatrix}\succeq\mathbf{0},\quad\forall q,\notag\\
    &\operatorname{tr}(\mathbf{T}_q)\leq t,\quad\forall q,\notag\\
    &p_n=p_{N+1-n},\quad n=1,\ldots,N/2.
    \label{prob:robust_sdp}
\end{align}
The equivalence follows from the fact that any feasible solution to \eqref{prob:robust_sdp} satisfies $\operatorname{tr}((\mathbf{K}^{(q)})^{-1})\leq\operatorname{tr}(\mathbf{T}_q)\leq t$, while any feasible solution to \eqref{prob:robust_epigraph} with symmetric power allocation admits $\mathbf{T}_q=(\mathbf{K}^{(q)})^{-1}$ in \eqref{prob:robust_sdp}. Since all constraints in \eqref{prob:robust_sdp} are affine equalities, inequalities, or linear matrix inequalities (LMIs), the problem is a standard convex SDP and can be solved to global optimality using off-the-shelf convex optimization solvers.

\subsubsection{Constraint Generation}\label{sec:generation}

The number of candidate geometries in $\mathcal{T}_Q$ grows exponentially with the number of targets. For instance, sampling each adjacent delay spacing at three points gives rise to as many as $3^{L-1}$ candidate geometries. Directly solving \eqref{prob:robust_sdp} with all the corresponding LMIs may therefore incur a prohibitive computational cost. To address this issue, we employ a constraint generation approach, which starts with a small subset of the geometry constraints and progressively incorporates the most violated constraints until a prescribed optimality tolerance is reached.

Let $\mathcal{Q}^{(k)}\subseteq\{1,\ldots,Q\}$ denote the set of active geometry constraints at the $k$-th iteration. Instead of solving the full SDP in \eqref{prob:robust_sdp}, we solve its restricted version with only the geometry constraints indexed by $\mathcal{Q}^{(k)}$. Equivalently, the restricted problem can be written as
\begin{equation}
    t^{(k)}=\min_{\mathbf{p}\in\mathcal{P}}\max_{q\in\mathcal{Q}^{(k)}}g(\mathbf{p};\boldsymbol{\tau}^{(q)}),
    \label{prob:restricted_robust}
\end{equation}
where $t^{(k)}$ denotes the optimal objective value and $\mathbf{p}^{(k)}$ denotes the corresponding optimal power allocation. By Proposition~\ref{prop:symmetric_optimality} and the same symmetrization argument for the restricted geometry set, symmetric power allocation can also be imposed in \eqref{prob:restricted_robust} without loss of optimality.

Let $t^\star$ denote the optimal value of the full problem in \eqref{prob:discrete_robust}. Since $\mathcal{Q}^{(k)}$ contains only a subset of all candidate indices, the restricted problem is a relaxation of the full problem. In particular, we have
\begin{align}
    t^{(k)}&=\min_{\mathbf{p}\in\mathcal{P}}\max_{q\in\mathcal{Q}^{(k)}}g(\mathbf{p};\boldsymbol{\tau}^{(q)})\leq\min_{\mathbf{p}\in\mathcal{P}}\max_{1\leq q\leq Q}g(\mathbf{p};\boldsymbol{\tau}^{(q)})=t^\star.
    \label{eq:objective_lower_bound}
\end{align}
Therefore, the optimal value of the restricted problem provides a lower bound on the optimal value of the full problem.

On the other hand, the power allocation $\mathbf{p}^{(k)}$ obtained from the restricted problem may yield a large CRB for geometries that are not included in $\mathcal{Q}^{(k)}$. To evaluate its performance over the entire candidate set, we identify the worst-case geometry as
\begin{equation}
    q^{(k)}\in\arg\max_{1\leq q\leq Q}g(\mathbf{p}^{(k)};\boldsymbol{\tau}^{(q)}),
    \label{eq:worst_geometry}
\end{equation}
and compute the corresponding objective value
\begin{equation}
    u^{(k)}=g(\mathbf{p}^{(k)};\boldsymbol{\tau}^{(q^{(k)})}).
    \label{eq:objective_upper_bound}
\end{equation}
Since $\mathbf{p}^{(k)}$ is feasible for the full problem, evaluating the full objective at $\mathbf{p}^{(k)}$ yields
\begin{align}
    t^\star=\min_{\mathbf{p}\in\mathcal{P}}\max_{1\leq q\leq Q}g(\mathbf{p};\boldsymbol{\tau}^{(q)})\leq\max_{1\leq q\leq Q}g(\mathbf{p}^{(k)};\boldsymbol{\tau}^{(q)})
    &=u^{(k)}.
\end{align}
Combining the above results yields
\begin{equation}
    t^{(k)}\leq t^\star\leq u^{(k)}.
    \label{eq:optimality_gap}
\end{equation}
For a prescribed tolerance $\epsilon>0$, the algorithm terminates when
\begin{equation}
    \frac{u^{(k)}-t^\star}{u^{(k)}}\leq\frac{u^{(k)}-t^{(k)}}{u^{(k)}}\leq\epsilon.
    \label{eq:stopping_criterion}
\end{equation}
Otherwise, we add the most violated geometry constraint to the active set, i.e., $\mathcal{Q}^{(k+1)}=\mathcal{Q}^{(k)}\cup\{q^{(k)}\}$, and solve the restricted SDP again. The overall procedure is summarized in Algorithm~\ref{alg:constraint_generation}.

\begin{algorithm}[t]
\caption{Robust Power Allocation via Constraint Generation}
\label{alg:constraint_generation}
\begin{algorithmic}[1]
\Require Candidate geometry set $\mathcal{T}_Q$, tolerance $\epsilon$.
\Ensure Robust power allocation $\mathbf{p}^{\star}$.
\State Initialize $\mathbf{p}^{(0)}=(P/N)\mathbf{1}$.
\State Select $q^{(0)}\in\arg\max_q g(\mathbf{p}^{(0)};\boldsymbol{\tau}^{(q)})$.
\State Set $\mathcal{Q}^{(1)}=\{q^{(0)}\}$ and $k=1$.
\Loop
    \State Solve the restricted SDP with $\mathcal{Q}^{(k)}$ to obtain $\mathbf{p}^{(k)}$ and $t^{(k)}$.
    \State Identify the worst-case geometry $q^{(k)}$ using \eqref{eq:worst_geometry}.
    \State Compute $u^{(k)}$ using \eqref{eq:objective_upper_bound}.
    \If{$(u^{(k)}-t^{(k)})/u^{(k)}\leq\epsilon$}
        \State \Return $\mathbf{p}^{\star}=\mathbf{p}^{(k)}$.
    \EndIf
    \State $\mathcal{Q}^{(k+1)}\gets\mathcal{Q}^{(k)}\cup\{q^{(k)}\}$.
    \State $k\gets k+1$.
\EndLoop
\end{algorithmic}
\end{algorithm}

Since the active set expands at each iteration, the feasible region of the restricted SDP gradually shrinks, and its optimal value $t^{(k)}$ is monotonically non-decreasing. Moreover, whenever \eqref{eq:stopping_criterion} is not satisfied, the most violated constraint must be absent from the current active set, provided that the restricted SDP is solved exactly. As the number of candidate geometries is finite, Algorithm~\ref{alg:constraint_generation} terminates after at most $Q$ iterations. In practice, only a small fraction of the candidate geometries are required to reach the prescribed optimality tolerance, substantially reducing the size of the SDP to be solved at each iteration, as will be demonstrated in Section~\ref{sec:results}.

\paperremark{rem:complexity} Directly solving \eqref{prob:robust_sdp} requires handling $Q$ LMIs of size $3L\times 3L$, where $Q$ can be as large as $3^{L-1}$ with three sampling points per adjacent delay spacing. By contrast, Algorithm~\ref{alg:constraint_generation} solves a sequence of smaller SDPs, with only $k$ LMIs at the $k$-th iteration. Identifying the most violated constraint incurs a complexity of $\mathcal{O}(Q(NL^2+L^3))$ per iteration. In the worst case, the algorithm requires $Q$ SDP solves and a total constraint identification complexity of $\mathcal{O}(Q^2(NL^2+L^3))$. In practice, however, the prescribed optimality tolerance can be reached within a small number of iterations $I\ll Q$, reducing the largest SDP to only $I$ LMIs and the total constraint identification complexity to $\mathcal{O}(IQ(NL^2+L^3))$. As will be demonstrated in Section~\ref{sec:results}, for a ten-target scenario with 19,683 candidate geometries, the algorithm converges within 5 iterations, reducing the number of LMIs in the largest SDP from 19,683 to 5.

More importantly, unlike conventional CRB-based designs that generally require re-optimization as the target parameters change, the proposed design only requires a one-time optimization for a given geometry uncertainty set. The resulting power allocation can be computed offline and reused across different target configurations as long as the prescribed coarse geometry constraints are satisfied, regardless of the actual scattering coefficients. Hence, the computational cost is incurred only once rather than for each individual sensing task, eliminating the need for online power allocation optimization.

\begin{table*}[t]
\centering
\caption{Target Geometries, Receiver Search Windows, and Algorithm Statistics}
\label{tab:simulation_setup}
\footnotesize
\renewcommand{\arraystretch}{1.3}
\setlength{\tabcolsep}{4pt}
\begin{tabular*}{\textwidth}{@{\extracolsep{\fill}}cccccccc@{}}
\toprule
$L$ & Scenario & \shortstack{Adjacent\\Spacing (m)} & \shortstack{Total\\Span (m)} & Target Ranges (m) & \shortstack{Search\\Window (m)} & $Q$ & Iterations \\
\midrule
5 & Sparse & $[6,13.5]$ & $[33,45]$ & 1.8, 11.19, 19.785, 28.14, 36.645 & $[0,48]$ & 51 & 3 \\
5 & Dense & $[2.85,3.15]$ & $[11.4,12.6]$ & 1.8, 4.68, 7.8, 10.755, 13.8 & $[0,18]$ & 81 & 3 \\
\midrule
10 & Sparse & $[6,13.5]$ & $[75,90]$ & \begin{tabular}{@{}c@{}}1.5, 11.25, 21.06, 31.02, 40.68,\\49.935, 59.61, 67.935, 75.93, 82.455\end{tabular} & $[0,94.5]$ & 9904 & 9 \\
10 & Dense & $[2.85,3.15]$ & $[25.65,28.35]$ & \begin{tabular}{@{}c@{}}1.5, 4.38, 7.5, 10.455, 13.5,\\16.365, 19.5, 22.425, 25.5, 28.515\end{tabular} & $[0,33]$ & 19683 & 5 \\
\bottomrule
\end{tabular*}
\end{table*}

\section{Numerical Results}\label{sec:results}

\subsection{Simulation Setup}\label{sec:setup}

We consider a monostatic OFDM sensing system with $N=64$ subcarriers occupying a total bandwidth of $N\Delta f=100$~MHz, corresponding to a nominal range resolution of $1.5$~m. We normalize the total transmit power to $P=N$ and set $p_{\min}=10^{-5}$ and $p_{\max}=2$. Four sensing scenarios with five and ten targets in sparse and dense environments are considered. The corresponding target geometries and receiver search windows are summarized in Table~\ref{tab:simulation_setup}.

For each scenario, the proposed power allocation scheme requires only the number of targets and the bounds on the adjacent target spacings and total range span specified in Table~\ref{tab:simulation_setup}. To construct the candidate geometry set $\mathcal{T}_Q$, we sample each adjacent spacing at the two endpoints and the midpoint of the prescribed interval and retain all $Q$ combinations satisfying the total span constraint. Note that none of the actual target geometries listed in Table~\ref{tab:simulation_setup} belongs to the corresponding discretized set $\mathcal{T}_Q$, although all satisfy the prescribed geometry constraints.

We employ Algorithm~\ref{alg:constraint_generation} to optimize the subcarrier powers, with the convergence tolerance set to $\epsilon=3\times10^{-5}$. The resulting SDPs are solved using CVX~\cite{cvx} with the SDPT3 solver~\cite{sdpt3}. As shown in Table~\ref{tab:simulation_setup}, the proposed algorithm converges within 9 iterations in all four scenarios. In particular, for the dense ten-target scenario with $19{,}683$ candidate geometries, only 5 iterations are required, reducing the number of LMIs in the largest SDP from $19{,}683$ to five. More importantly, the optimization is performed only once for each geometry uncertainty set, and the resulting power allocation is reused for all admissible target geometries, scattering coefficients, and signal-to-noise ratios (SNRs).

For comparison, we consider the following three benchmark schemes under the same power constraints in \eqref{eq:power_constraints}.
\begin{itemize}
    \item \textit{Uniform power allocation}: The transmit power is equally distributed across all subcarriers, i.e., $p_n=P/N$, $\forall n$.
    \item \textit{Edge power allocation}: The RMS bandwidth is maximized by preferentially allocating power to symmetric subcarrier pairs from the band edges inward, as discussed in Section~\ref{sec:two}.
    \item \textit{Oracle power allocation}: The original CRB minimization problem in \eqref{prob:oracle} is solved with perfect knowledge of the target delays and complex scattering coefficients for each realization of the target parameters.
\end{itemize}
For each value of $L$, we generate 200 independent realizations of the complex scattering coefficients, with their magnitudes in dB and phases independently drawn from uniform distributions over $[-5,5]$ and $[-\pi,\pi)$, respectively. The scattering coefficients are subsequently normalized such that $\|\boldsymbol{\beta}\|_2^2=L$. The same realizations are used in the sparse and dense scenarios to facilitate a fair comparison. We emphasize that these distributions are used solely for performance evaluation and are unknown to the proposed power allocation scheme.

\begin{figure*}[!t]
\centering
\includegraphics[width=1.8\columnwidth,trim=3bp 0bp 4bp 0bp,clip]{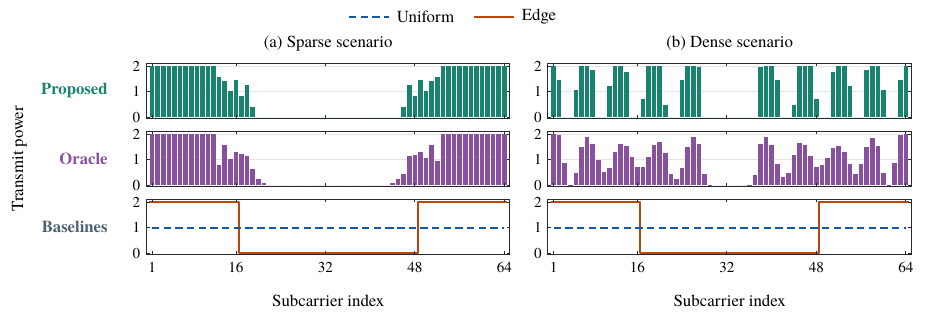}
\caption{Subcarrier power allocation for five targets in (a) sparse and (b) dense scenarios.}
\label{fig:power5}
\vspace{6pt}
\includegraphics[width=1.8\columnwidth,trim=3bp 0bp 4bp 0bp,clip]{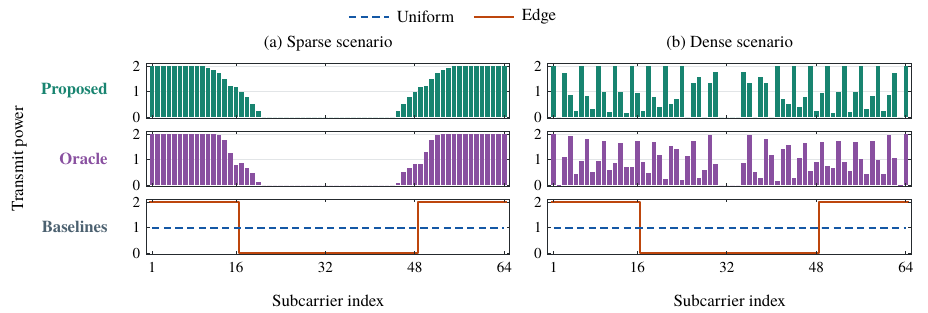}
\caption{Subcarrier power allocation for ten targets in (a) sparse and (b) dense scenarios.}
\label{fig:power10}
\end{figure*}

\subsection{Subcarrier Power Allocation}
\label{subsec:power_allocation}

Figs.~\ref{fig:power5} and~\ref{fig:power10} illustrate the subcarrier power allocations of the four schemes for five and ten targets, respectively. For the oracle benchmark, we plot the average power allocation over 200 independent realizations of the scattering coefficients. Interestingly, despite the limited prior information, the proposed design closely resembles the mean oracle power profile in both sparse and dense scenarios.

In the sparse scenarios shown in Figs.~\ref{fig:power5}(a) and~\ref{fig:power10}(a), both schemes concentrate most of the transmit power near the band edges, with a more gradual reduction in power toward the band center compared to edge allocation. This observation is consistent with the analysis in Section~\ref{sec:two}, where maximizing the RMS bandwidth is shown to be near-optimal for sufficiently isolated targets. In the dense scenarios shown in Figs.~\ref{fig:power5}(b) and~\ref{fig:power10}(b), both schemes allocate a substantial portion of the transmit power to selected interior subcarriers, resulting in highly nonuniform power profiles. Recall that for closely spaced targets, the benefit of increasing the RMS bandwidth may be offset by information loss and inter-target coupling. Redistributing power among interior subcarriers allows for more favorable ACF slopes and curvatures at the relevant delay differences, at the expense of reduced RMS bandwidth.

\begin{figure*}[!t]
\centering
\includegraphics[width=1.8\columnwidth,trim=0 2bp 0 5bp,clip]{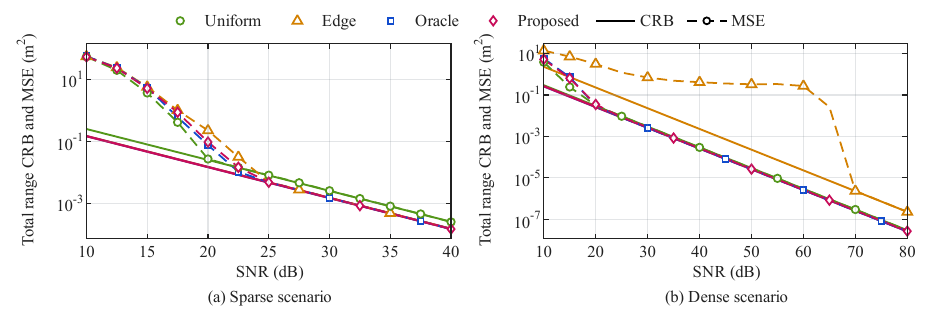}
\caption{Average ranging CRB and MSE versus SNR for five targets in (a) sparse and (b) dense scenarios.}
\label{fig:mse5}
\vspace{6pt}
\includegraphics[width=1.8\columnwidth,trim=0 2bp 0 5bp,clip]{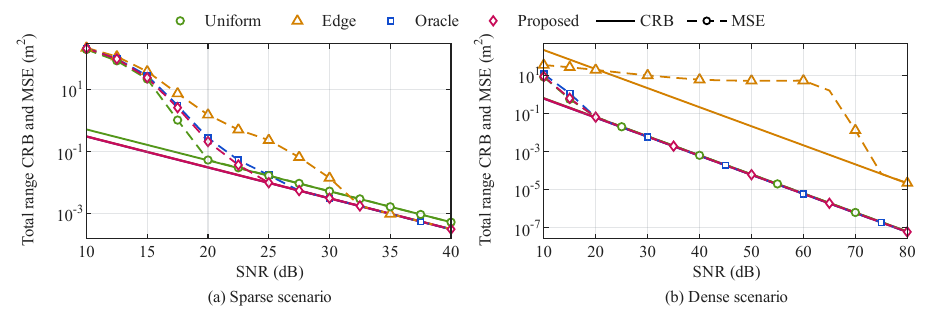}
\caption{Average ranging CRB and MSE versus SNR for ten targets in (a) sparse and (b) dense scenarios.}
\label{fig:mse10}
\end{figure*}

\subsection{Ranging Performance}
\label{subsec:ranging_performance}

\subsubsection{Performance Evaluation}

We define the SNR as $P/\sigma^2$ and vary it from 10 to 40~dB in steps of 2.5~dB for the sparse scenarios and from 10 to 80~dB in steps of 5~dB for the dense scenarios. For each power allocation scheme, the average ranging CRB is obtained by multiplying the sum of the delay CRBs in \eqref{eq:delay_crb} by $c^2/4$ and averaging over the 200 realizations of the scattering coefficients.

To evaluate the actual ranging performance, we employ the same maximum likelihood (ML) estimation algorithm for all four schemes. By eliminating the unknown scattering coefficients via variable projection~\cite{vp}, the ML estimation of the target delays reduces to
\begin{equation}
    \hat{\boldsymbol{\tau}}=\arg\min_{\boldsymbol{\tau}}\left\|\mathbf{P}_{\mathbf{A}}^\perp\mathbf{y}\right\|_2^2.
    \label{eq:ml_estimation}
\end{equation}
To approximately solve \eqref{eq:ml_estimation}, we employ orthogonal matching pursuit (OMP)~\cite{omp} to obtain multiple initial delay estimates within the search windows specified in Table~\ref{tab:simulation_setup}, followed by damped Gauss--Newton iterations~\cite{gn} for joint delay refinement. The solution yielding the smallest residual is selected as the final estimate. In particular, OMP employs up to 32 initializations on a grid with spacing $0.1T_s$, subject to a minimum adjacent delay spacing of $0.75\Delta_{\min}$ and a maximum delay span of $\Gamma_{\max}$. Up to 8 distinct solutions are refined for a maximum of 120 iterations each. For large residuals, additional subspace-based initializations~\cite{esprit} and residual-based delay updates are employed. For each realization of the scattering coefficients, we generate 25 independent noise realizations shared by all four schemes. The ranging MSE is obtained by averaging the total squared ranging error $(c^2/4)\|\hat{\boldsymbol{\tau}}-\boldsymbol{\tau}\|_2^2$ over the resulting 5000 Monte Carlo trials at each SNR.

\begin{table}[!t]
\centering
\caption{Average Ranging CRB Comparison}
\label{tab:crb_comparison}
\footnotesize
\renewcommand{\arraystretch}{1.25}
\setlength{\tabcolsep}{3pt}
\begin{tabular*}{\columnwidth}{@{\extracolsep{\fill}}ccccc@{}}
\toprule
$L$ & Scenario & \shortstack{CRB Increase of the Proposed\\Scheme over the Oracle (\%)} & \shortstack{Proposed/\\Uniform} & \shortstack{Proposed/\\Edge} \\
\midrule
5 & Sparse & 0.38 & 0.5882 & 0.9864 \\
5 & Dense & 2.73 & 0.8958 & 0.1159 \\
\midrule
10 & Sparse & 0.51 & 0.5912 & 0.9936 \\
10 & Dense & 1.50 & 0.9533 & 0.0029 \\
\bottomrule
\end{tabular*}
\end{table}

\begin{table}[!t]
\centering
\caption{Ratios of Maximum Average Ranging CRBs Over the Test Geometries}
\label{tab:worst_case_crb}
\footnotesize
\renewcommand{\arraystretch}{1.25}
\setlength{\tabcolsep}{3pt}
\begin{tabular*}{\columnwidth}{@{\extracolsep{\fill}}cccc@{}}
\toprule
$L$ & Scenario & Proposed/Uniform & Proposed/Edge \\
\midrule
5 & Sparse & 0.5903 & 0.9922 \\
5 & Dense & 0.9074 & 0.0901 \\
\midrule
10 & Sparse & 0.5935 & 0.9895 \\
10 & Dense & 0.9544 & 0.0017 \\
\bottomrule
\end{tabular*}
\vspace{3pt}

\parbox{\columnwidth}{\footnotesize For each scheme, the maximum average ranging CRB is evaluated over the same 4096 test geometries in each scenario.}
\end{table}

\subsubsection{Average Ranging CRB}

Table~\ref{tab:crb_comparison} summarizes the average ranging CRB performance of the proposed scheme relative to the three benchmarks. Since the CRB scales linearly with the noise variance, the corresponding CRB ratios are independent of the SNR.

Remarkably, the proposed scheme incurs an increase of only $0.38\%$ to $2.73\%$ in the average ranging CRB relative to the oracle across the four target geometries in Table~\ref{tab:simulation_setup}. Recall that the oracle optimizes the subcarrier powers for each realization of the target parameters, whereas the proposed scheme employs a single power allocation for each geometry uncertainty set without any knowledge of the scattering coefficients. These results suggest that coarse information about the relative target geometry may suffice to achieve near-oracle ranging CRB performance. In the sparse scenarios, the proposed scheme achieves a slightly lower average ranging CRB than edge allocation and outperforms uniform allocation by $41.2\%$ and $40.9\%$ for five and ten targets, respectively, corresponding to SNR gains of 2.30 and 2.28~dB at a given ranging CRB.

The advantage of the proposed scheme over edge allocation becomes particularly pronounced in dense scenarios. For instance, with ten targets, the ratio of the average ranging CRB of the proposed scheme to that of edge allocation decreases from $0.9936$ to $0.0029$ as the target distribution changes from sparse to dense. This observation corroborates our theoretical analysis in Section~\ref{sec:two} that maximizing the RMS bandwidth, although optimal for single-target ranging, may severely compromise multi-target ranging accuracy.

To further evaluate the robustness of the proposed design against variations in target geometry, we generate 4096 additional target geometries for each scenario using a Halton sequence within the prescribed geometry constraints, while keeping the optimized power allocation unchanged. For each scheme, we compute the average ranging CRB at each target geometry and subsequently take the maximum over the entire test set. Table~\ref{tab:worst_case_crb} reports the ratios of the resulting maximum average ranging CRBs. The proposed scheme consistently outperforms both uniform and edge allocation under this metric across all four scenarios, demonstrating the effectiveness of the proposed robust design.

\subsubsection{Ranging MSE}

Figs.~\ref{fig:mse5} and~\ref{fig:mse10} compare the average ranging CRBs and empirical MSEs of the four schemes as functions of the SNR. In all four scenarios, the proposed scheme achieves an MSE close to that of the oracle and approaches its corresponding CRB at sufficiently high SNRs.

In the sparse scenarios shown in Figs.~\ref{fig:mse5}(a) and~\ref{fig:mse10}(a), at a target ranging MSE of $10^{-2}~\mathrm{m}^2$, the proposed scheme achieves an SNR gain of approximately 0.7~dB over both uniform and edge allocation for five targets. For ten targets, the corresponding gains increase to 2.3 and 5.4~dB, respectively. Interestingly, the latter gain is achieved despite the nearly identical ranging CRBs of the proposed scheme and edge allocation. Moreover, uniform allocation outperforms the oracle at some intermediate SNRs. These observations highlight the local nature of the CRB, which does not fully capture the impact of large estimation errors in the threshold region.

In the dense scenarios shown in Figs.~\ref{fig:mse5}(b) and~\ref{fig:mse10}(b), the proposed scheme achieves modest SNR gains over uniform allocation but substantially outperforms edge allocation. In particular, at the same target MSE of $10^{-2}~\mathrm{m}^2$, the proposed scheme achieves SNR gains of over 40~dB relative to edge allocation for both five and ten targets. Such substantial gains arise from the combined benefits of a lower ranging CRB and a significantly reduced SNR threshold.

Finally, note that the MSE of edge allocation in Fig.~\ref{fig:mse10}(b) falls below the corresponding CRB at low SNRs. This can be attributed, at least in part, to the estimation bias introduced by restricting the delay search to a finite window~\cite[Sec.~II-B]{martin2011}, since the CRB in \eqref{eq:crb_matrix} assumes local unbiasedness.

\section{Conclusion}\label{sec:conclusion}

In this paper, we investigated CRB-oriented power allocation for OFDM-based multi-target ranging with limited prior information. By exploiting the structure of the multi-target CRB, we established an optimization criterion independent of the unknown complex scattering coefficients and proved that symmetric power allocation can be imposed without loss of optimality. The resulting robust power allocation problem was shown to be equivalent to worst-case normalized CRB minimization, requiring only the number of targets and coarse information about their relative geometry. Moreover, our theoretical analysis revealed the distinct roles of the RMS bandwidth, the ACF mainlobe and sidelobes, and their derivatives in determining multi-target ranging accuracy. In particular, maximizing the RMS bandwidth, although optimal for single-target ranging, may severely compromise multi-target ranging accuracy due to information loss and inter-target coupling. Numerical results demonstrated that, despite the limited prior information, the proposed design incurs less than a 3\% increase in the average ranging CRB relative to an oracle with perfect knowledge of all target parameters in the considered scenarios. These results suggest that accurate knowledge of target parameters may not be necessary to achieve near-optimal sensing performance.

\appendices
\hypersetup{linkcolor=black}
\section{Proof of Proposition~\ref{prop:symmetric_optimality}}\label{proof_prop_1}
\hypersetup{linkcolor=blue}
For any feasible power allocation $\mathbf{p}\in\mathcal{P}$, define its frequency-reflected counterpart $\mathbf{p}_{\mathrm{r}}$ as $[\mathbf{p}_{\mathrm{r}}]_n=p_{N+1-n}$ for all $n$. Since $\omega_n=-\omega_{N+1-n}$, it follows from \eqref{eq:correlation_function} that
\begin{equation}
    \mathbf{C}_m(\mathbf{p}_{\mathrm{r}},\boldsymbol{\tau})=(-1)^m\mathbf{C}_m^*(\mathbf{p},\boldsymbol{\tau}).
\end{equation}
Substituting the above relationship into \eqref{eq:K_correlation} yields
\begin{equation}
    \mathbf{K}(\mathbf{p}_{\mathrm{r}},\boldsymbol{\tau})=\mathbf{K}^*(\mathbf{p},\boldsymbol{\tau}),
    \label{eq:K_reflection}
\end{equation}
which, together with \eqref{eq:delay_crb}, implies that
\begin{equation}
    f(\mathbf{p}_{\mathrm{r}};\boldsymbol{\tau},\boldsymbol{\beta})=f(\mathbf{p};\boldsymbol{\tau},\boldsymbol{\beta}^*).
    \label{eq:crb_reflection}
\end{equation}

Consider the symmetric power allocation $\mathbf{p}_{\mathrm{s}}=(\mathbf{p}+\mathbf{p}_{\mathrm{r}})/2$, which remains feasible under \eqref{eq:power_constraints}. Note from \eqref{eq:joint_fim} that the joint FIM is affine in $\mathbf{p}$. Since the delay CRB is the trace of a principal block of the inverse joint FIM, $f(\mathbf{p};\boldsymbol{\tau},\boldsymbol{\beta})$ is convex in $\mathbf{p}$. Therefore, by Jensen's inequality and \eqref{eq:crb_reflection}, we have
\begin{align}
    f(\mathbf{p}_{\mathrm{s}};\boldsymbol{\tau},\boldsymbol{\beta})&\leq\frac{1}{2}\left[f(\mathbf{p};\boldsymbol{\tau},\boldsymbol{\beta})+f(\mathbf{p}_{\mathrm{r}};\boldsymbol{\tau},\boldsymbol{\beta})\right]\notag\\
    &=\frac{1}{2}\left[f(\mathbf{p};\boldsymbol{\tau},\boldsymbol{\beta})+f(\mathbf{p};\boldsymbol{\tau},\boldsymbol{\beta}^*)\right].
\end{align}
Since $\boldsymbol{\beta}$ and $\boldsymbol{\beta}^*$ have identical magnitudes, multiplying both sides by $2\rho_{\min}^2/\sigma^2$ and taking the supremum over all nonzero complex scattering coefficients yields
\begin{align}
    g(\mathbf{p}_{\mathrm{s}};\boldsymbol{\tau})&\leq\sup_{\boldsymbol{\beta}\in\mathbb{C}^L}\frac{2\rho_{\min}^2}{\sigma^2}f(\mathbf{p};\boldsymbol{\tau},\boldsymbol{\beta})\leq g(\mathbf{p};\boldsymbol{\tau}),
    \label{eq:symmetrization_inequality}
\end{align}
where we have used \eqref{eq:normalized_worst_case_crb} for the symmetric allocation $\mathbf{p}_{\mathrm{s}}$ and the upper bound in \eqref{eq:crb_upper_bound}.

Since \eqref{eq:symmetrization_inequality} holds for any $\boldsymbol{\tau}\in\mathcal{T}_0$, taking the supremum over $\mathcal{T}_0$ gives
\begin{equation}
    \sup_{\boldsymbol{\tau}\in\mathcal{T}_0}g(\mathbf{p}_{\mathrm{s}};\boldsymbol{\tau})\leq\sup_{\boldsymbol{\tau}\in\mathcal{T}_0}g(\mathbf{p};\boldsymbol{\tau}),
\end{equation}
which establishes that symmetric power allocation can be imposed in \eqref{prob:robust} without loss of optimality. Furthermore, minimizing all three terms in \eqref{eq:symmetrization_inequality} over $\mathbf{p}\in\mathcal{P}$ after taking the supremum over $\boldsymbol{\tau}\in\mathcal{T}_0$ yields \eqref{eq:minimax_equivalence}, completing the proof.
\IEEEtriggeratref{14}
\bibliographystyle{IEEEtran}
\bibliography{references}
\end{document}